\documentclass[12pt]{article}
\usepackage[T1]{fontenc}
\usepackage{amsmath,mathtools,amsthm,thm-restate}
\usepackage{newpxtext,newpxmath}
\usepackage[protrusion=true,expansion=true]{microtype}
\usepackage[margin=1.15in]{geometry}
\usepackage{enumitem}
\usepackage{tikz}
\usetikzlibrary{calc,decorations.pathreplacing}
\definecolor{pastelblue}{HTML}{BFD7F2}
\definecolor{pastelpink}{HTML}{F9C6D3}
\definecolor{pastelgreen}{HTML}{C9E8C4}
\definecolor{pastelyellow}{HTML}{FBEFB5}
\definecolor{pastelpurple}{HTML}{DCCDEB}
\usepackage[colorlinks=true,linkcolor=blue!50!black,citecolor=blue!50!black,urlcolor=blue!50!black]{hyperref}

\newtheorem{theorem}{Theorem}
\makeatletter
\newcommand{\sharedtheorem}[2]{%
  \newtheorem{#1}{#2}%
  \expandafter\let\csname c@#1\endcsname\c@theorem}
\makeatother
\sharedtheorem{lemma}{Lemma}
\sharedtheorem{corollary}{Corollary}
\sharedtheorem{claim}{Claim}
\sharedtheorem{observation}{Observation}
\theoremstyle{remark}

\newcommand{\OPT}{\mathrm{OPT}}
\newcommand{\eqv}[1]{\mathrel{\approx_{#1}}}
\newcommand{\Root}[2]{\mathsf{root}(#1,\langle #2\rangle)}

\title{It is sufficient to beat the tortoise:\\ one rotation per access\\ is as hard as dynamic optimality}
\author{John Iacono\\{\normalsize Universit\'e libre de Bruxelles}}
\date{}

\begin{document}
\maketitle

\begin{abstract}
For an integer $t\ge1$, call a binary search tree (BST) algorithm a \emph{$t$-tortoise} if it
performs at most one rotation in any $t$ consecutive accesses, and only within distance three of its
root. We show that if there is an online BST algorithm
that is $O(1)$-competitive with the best offline $1$-tortoise, then
there is an online BST algorithm that is dynamically optimal. As a special case, if splay trees are
$O(1)$-competitive with the best offline $1$-tortoise, then splay trees themselves are dynamically
optimal. More generally, a $c$-competitive algorithm against the $t$-tortoise can be transformed, at constant-factor cost, into
an $O(ct)$-competitive algorithm against the optimal offline BST.\end{abstract}

\section{Introduction}

A binary search tree (BST) algorithm executes a sequence of \emph{accesses} $X=x_1,x_2,\ldots,x_m$ on a BST with $n$ nodes.
In the rotation-based BST model~\cite{DBLP:journals/siamcomp/Wilber89,DBLP:conf/soda/DemaineHIKP09}, to
execute an access to $x_i$, a pointer starts at the root and performs unit-cost operations, each of which moves the pointer
to a child or the parent of the node it points to, or rotates that node with its parent.
The main requirement is that during the execution of the access $x_i$, the pointer must visit $x_i$. 
The cost of the offline optimum, $\OPT(X)$, is the minimum cost of executing $X$ by an offline
algorithm, which knows $X$ in advance and chooses its initial tree.
A BST algorithm is
\emph{$c$-competitive}, where $c$ need not be a constant and may depend on~$n$, if there is a function $f$
such that its cost on every access sequence $X$ is at most $c\,\OPT(X)+f(n)$. An algorithm is \emph{dynamically optimal} if it is $O(1)$-competitive. The \emph{dynamic optimality conjecture} posits that there is an online BST algorithm that is dynamically optimal. Sleator and Tarjan conjectured that splay trees
are dynamically optimal~\cite{DBLP:journals/jacm/SleatorT85}. The best competitive ratio known for any online BST
is $O(\log\log n)$, first achieved by tango trees~\cite{DBLP:journals/siamcomp/DemaineHIP07} and then by multi-splay
trees~\cite{DBLP:conf/soda/WangDS06}; chain-splay trees~\cite{DBLP:journals/ipl/Georgakopoulos08} and the trees of
Bose et al.~\cite{DBLP:conf/swat/BoseDDF10} have the same competitive ratio. For the two main candidates for dynamic optimality, sublogarithmic ratios are
recent. Splay trees are $O(\log\log n\cdot(\log\log\log n)^2)$-competitive~\cite{DBLP:journals/corr/abs-2607-18498}.
Greedy~\cite{Lucas88,DBLP:conf/esa/Munro00,DBLP:conf/soda/DemaineHIKP09} is $2^{O(\sqrt{\log\log n})}$-competitive~\cite{DBLP:journals/corr/abs-2608-04410}, and
$O(\log\log n)$-competitive by a subsequent analysis~\cite{L26}.

The dynamic optimality conjecture has led to a large body of work, of which we mention only a part;
see the surveys~\cite{DBLP:conf/birthday/Iacono13,DBLP:phd/dnb/Kozma16,DBLP:journals/corr/ChalermsookG0MS16,DBLP:conf/birthday/BoseHM13}.
Splay trees have many of the properties that dynamic optimality would imply, among them static
optimality and the working-set property~\cite{DBLP:journals/jacm/SleatorT85}, linear-time sequential
access~\cite{DBLP:journals/combinatorica/Tarjan85,DBLP:journals/tcs/Elmasry04,DBLP:conf/isaac/KakimuraT26}, the dynamic finger
property~\cite{DBLP:journals/siamcomp/ColeMSS00,DBLP:journals/siamcomp/Cole00}, near-linear bounds towards the deque
conjecture~\cite{DBLP:journals/combinatorica/Sundar92,DBLP:conf/soda/Pettie08}, and linear cost on preorder and postorder
sequences~\cite{DBLP:journals/sigact/ChaudhuriH93,DBLP:conf/wads/LevyT19}; see also~\cite{DBLP:conf/dimacs/Lucas91}. Greedy has many
of the same properties and
more~\cite{DBLP:conf/wads/Fox11,DBLP:journals/corr/abs-1102-4523,DBLP:conf/wads/ChalermsookG0MS15,DBLP:conf/focs/ChalermsookG0MS15,DBLP:conf/soda/IaconoL16,DBLP:conf/soda/ChalermsookGJAP23,DBLP:conf/soda/ChalermsookPY24}.
Other data structures and BSTs have further strong access bounds, such as the unified bound and linear
cost on pattern-avoiding sequences, or combine several
bounds~\cite{DBLP:conf/soda/Iacono01a,DBLP:journals/tcs/BadoiuCDI07,DBLP:conf/wads/DerryberryS09,DBLP:journals/algorithmica/BoseDDH12,DBLP:conf/icalp/BoseCFL12,DBLP:conf/icalp/DemaineILO13,CQW26a,DMWY26}.
Lower bounds on $\OPT$ go back to Wilber~\cite{DBLP:journals/siamcomp/Wilber89} and were extended and unified
in~\cite{DSW05,DBLP:conf/soda/DemaineHIKP09}; how these bounds relate to each other and to $\OPT$ is studied
in~\cite{DBLP:journals/toc/ChalermsookCS23,DBLP:conf/esa/LecomteW20,DBLP:conf/isaac/JiangLWY24,CQW26b}, and
further bounds on $\OPT$ in~\cite{DBLP:journals/tcs/KujalaE08,DBLP:conf/esa/ChalermsookJ20,DBLP:conf/stoc/Berendsohn0O24,DBLP:conf/icalp/Chalermsook0JPY24}.
Dynamic optimality has also been studied for other structures, among them skip lists and
B-trees~\cite{DBLP:conf/soda/BoseDL08}, heaps~\cite{DBLP:journals/siamcomp/KozmaS20,DBLP:journals/corr/abs-1908-00563}, search
trees on trees~\cite{DBLP:journals/talg/BoseCIKL23,DBLP:conf/soda/BerendsohnK22}, and an extended model of
trees~\cite{DBLP:conf/wads/Fredman11}.

Upper bounds of this kind usually charge the algorithm against an \emph{adversary tree}. For static
optimality~\cite{DBLP:journals/jacm/SleatorT85} the adversary is a static tree: weights derived from its depths turn the access
lemma into an amortized bound of $O(1+\text{depth})$ per splay, where depth is that of the accessed key
in the adversary tree. Lazy finger and weighted dynamic finger bounds compare against a static tree
together with a moving finger~\cite{DBLP:conf/isaac/BoseDIL14,DBLP:conf/soda/IaconoL16}, and multi-finger bounds allow
several fingers~\cite{DBLP:conf/isaac/ChalermsookG0MS18}. To compete with an adversary tree that changes, one
must also pay for the change in potential caused by each of its rotations. Georgakopoulos did this for
dynamic balanced trees with a reweighing lemma~\cite{DBLP:journals/jal/Georgakopoulos04}. The recent bound for splay trees charges
directly to the optimal tree~\cite{DBLP:journals/corr/abs-2607-18498}: ranks are defined by depths in the optimal tree, and
much of the work goes into absorbing the change in ranks when that tree rotates. One difficulty is that
the optimal tree may perform many rotations during a single access, and the potential has to absorb all
of them at once.

We consider the continuum between a static BST that never rotates and a rotation-based BST that may rotate arbitrarily often. In between are the \emph{tortoises}: for an integer
$t\ge1$, a \emph{$t$-tortoise} is an offline BST algorithm that performs at most one rotation in any $t$
consecutive accesses, each within distance three of its root. Let $\OPT_t(X)$ be the cost of the best offline $t$-tortoise on $X$. A $t$-tortoise is also a
$t'$-tortoise for $t'\le t$, so $\OPT_t$ grows with $t$, and being competitive with $\OPT_t$ becomes
easier as $t$ grows. We show that being competitive with $\OPT_t$ is as hard as being competitive with $\OPT$, up to a
factor $O(t)$. In particular, the existence of a dynamically optimal online BST algorithm is equivalent to the
existence of an online BST algorithm that is $O(1)$-competitive with the $1$-tortoise. The results hold for every integer $t\ge1$, which may be a function of $n$.

Adversaries whose speed of restructuring is limited are not new. Bender, Farach-Colton and
Kuszmaul~\cite{DBLP:conf/innovations/BenderFK22} introduced them for \emph{external-memory} search trees, as a continuum between
static and dynamic optimality, and asked for the same continuum for internal-memory search trees.
The $t$-tortoise is a BST version of their notion. We compare the two in Section~\ref{sec:related}.

We now present our main theorems. Theorem~\ref{thm:any} is our general result, and
Theorem~\ref{thm:root} is a more specialized result for algorithms that need no transformation.
For an algorithm $A$ and a BST $T$ on the keys, $A_T(X)$ is the cost of $A$ on $X$ when it starts
from the initial tree $T$.

\begin{restatable}{theorem}{thmany}\label{thm:any}
If an online BST algorithm $A$ is $c$-competitive with the best offline $t$-tortoise, then there exists an online BST
algorithm $A^*$ that is $O(ct)$-competitive with $\OPT$. Here $A^*$ is a simple modification of $A$ with
$A^*_T(X)=O(A_T(X))$ for every initial tree $T$ and every $X$. In particular, if $A$ is $O(1)$-competitive with the best offline $1$-tortoise,
then $A^*$ is dynamically optimal.
\end{restatable}

\begin{restatable}{theorem}{thmroot}\label{thm:root}
If a BST algorithm $A$ moves the accessed key to the root, so that after every access the accessed key is the
root and an access to a key which is already the root changes nothing and costs $1$, and if $A$ is $c$-competitive
with the best offline $t$-tortoise, then $A$ itself is $(12t+48)c$-competitive with $\OPT$. In particular, it is
$60c$-competitive with $\OPT$ if it is $c$-competitive with the best offline $1$-tortoise. Splay trees meet
the requirements of this theorem.
\end{restatable}

The factor $t$ cannot be avoided by this reduction: for each access of $X$ it executes about $t$
accesses per rotation of the tortoise, and each of them costs any algorithm at least $1$. So for $t$
growing with $n$ the conclusion weakens accordingly. For example, ratio $O(1)$ against the
$(\log\log n)$-tortoise gives ratio $O(\log\log n)$ against $\OPT$, which is no better than what is
known~\cite{DBLP:journals/siamcomp/DemaineHIP07,DBLP:conf/soda/WangDS06}.

\paragraph{Idea.}
A $t$-tortoise cannot follow $\OPT$ access by access, since $\OPT$ may perform many rotations during one
access. We give the tortoise time instead, by repeating each access of $X$ as many times as needed. For an
algorithm that moves the accessed key to the root, a repeat costs one and changes nothing, because the
key is already at the root. The tortoise keeps the accessed key $x_i$ at its root. It uses the repeats of
$x_i$ to rebuild the two subtrees of $x_i$ into the shape needed for access $i+1$, by rotations near its
root at $O(1)$ cost each, one every $t$ repeats. The same rebuilding technique, essentially known from the normal form of
Chmel et al.~\cite{DBLP:journals/corr/abs-2607-18498}, makes any algorithm move the accessed key to the root at a constant
factor in cost while keeping it online, which gives Theorem~\ref{thm:any}.

\paragraph{What we do not show.}
We do not show that if an algorithm is $O(1)$-competitive with the $1$-tortoise, then the $1$-tortoise is
dynamically optimal, that is, that $\OPT_1(X)=O(\OPT(X))$ for every $X$. We do not expect this: a
$1$-tortoise performs at most one rotation per access, and only near its root, while $\OPT$ may perform
many rotations during a single access, anywhere on the access path. The theorems never compare
$\OPT_1$ with $\OPT$ on the same sequence. From $X$ we build the sequence $X^{(K)}$, which repeats each
access of $X$ often enough for a $t$-tortoise to perform near its root, one rotation every $t$ accesses,
the restructuring that $\OPT$ performs on $X$. Only on this padded sequence is the tortoise as good as
$\OPT$: $\OPT_t(X^{(K)})=O(t\,\OPT(X))$. The hypothesis that $A$ is competitive with the tortoise is
used only on padded sequences, and the conclusion transfers back to $X$ because a move-to-root
algorithm pays only $1$ for each repeat and is otherwise unaffected by it. So competitiveness with a
weak adversary on every sequence, padded ones included, implies competitiveness with $\OPT$, even
though, somewhat counterintuitively, the weak adversary itself may be far from optimal on sequences that are not padded.

\subsection{Related work}\label{sec:related}

\paragraph{Speed-limited adversaries in external memory.}
The idea of comparing against an offline structure that may restructure itself only slowly is due to
Bender, Farach-Colton and Kuszmaul~\cite{DBLP:conf/innovations/BenderFK22}, in the external-memory model. Earlier work on
dynamic optimality in external memory considered restricted classes of skip lists and
B-trees~\cite{DBLP:conf/soda/BoseDL08} and B-trees modified by a notion of
rotation~\cite{DBLP:journals/mst/DemaineIKL21}. Bender et al.\ argue that such trees are far from optimal on update-heavy
workloads, and consider instead \emph{buffered-propagation trees}, which buffer updates in internal
nodes and may change their fanouts and pivots. A \emph{$K$-speed-limited} buffered-propagation tree
may devote at most a $1/K$ fraction of its I/Os to restructuring itself. Equivalently, restructuring
I/Os cost $K$ times as much as other I/Os. An input is \emph{$K$-smooth} if the best $K$-speed-limited
tree is within a constant factor of the best unrestricted one. They observe that competing with
$K$-speed-limited trees interpolates between static optimality ($K=\infty$) and dynamic optimality
($K=1$). Their J$\varepsilon$llo tree is statically optimal and, for
$\delta\in(0,1)\cap\Omega(\log\log N/\log B)$, $O(1/\delta)$-competitive with every
$B^{3\delta}$-speed-limited buffered-propagation tree, with a factor $B^{3\delta}$ of augmentation in
cache size. They leave the same continuum for internal-memory search trees as an open problem.

The $t$-tortoise is a version of this notion for BSTs, with two differences. Rotations are rationed per
access rather than as a fraction of the total cost, and they must occur near the root. A $t$-tortoise
performs at most $\lceil m/t\rceil$ rotations on $m$ accesses, while its cost is at least $m$, so it
spends at most about a $1/t$ fraction of its cost on rotations. It is therefore, up to rounding, a
$t$-speed-limited BST in their sense, and an algorithm that is competitive with the best
$t$-speed-limited BST is competitive with $\OPT_t$. Theorem~\ref{thm:any} thus answers the BST
version of their question for constant speed limits: for constant $t$, competing with a
$t$-speed-limited adversary is as hard as dynamic optimality. For nonconstant $t$ the reduction loses a
factor $O(t)$. Whether some online BST is $O(1)$-competitive with, say, $(\log n)$-speed-limited BSTs,
as the J$\varepsilon$llo tree is in its model for large enough $K$, remains open.

\paragraph{Restricted and unrestricted adversaries for BSTs.}
Comparing an online algorithm with a weakened offline adversary is a standard device in competitive
analysis. It goes back to Sleator and Tarjan's analysis of paging against an adversary with a smaller
cache~\cite{DBLP:journals/cacm/SleatorT85}.
Besides the static and finger-based adversaries and the dynamic balanced trees of
Georgakopoulos~\cite{DBLP:journals/jal/Georgakopoulos04} mentioned above, other restricted adversaries have been studied. Iacono and
Pareek~\cite{DBLP:journals/corr/abs-2610-29574} restrict the shape rather than the speed of the trees: they give an online
BB[$\alpha$]-tree that is $O(1)$-competitive with the best offline BST that maintains the BB[$\alpha$]
invariant. At the other extreme, Blum, Chawla and Kalai~\cite{DBLP:journals/algorithmica/BlumCK03} give a computationally
inefficient online algorithm that is $O(1)$-competitive with $\OPT$ if the online algorithm may
rotate for free after each access (\emph{dynamic search optimality}). There the online algorithm's
rotations are free. Here the online algorithm pays as usual and the offline algorithm's rotations are
rationed. Iacono~\cite{DBLP:journals/algorithmica/Iacono05} weakens the adversary in another way: splay trees are
\emph{key-independently optimal}, that is, $O(1)$-competitive with $\OPT$ in expectation when the keys
are assigned at random.

\paragraph{Other sufficient conditions for dynamic optimality.}
Theorems~\ref{thm:any} and~\ref{thm:root} reduce dynamic optimality to a statement that looks weaker.
Other reductions are known. Iacono~\cite{DBLP:conf/birthday/Iacono13} gives an online BST algorithm that is
dynamically optimal if any online BST algorithm is, and Bose et al.~\cite{DBLP:conf/icalp/BoseCFL12} show that
if some online BST algorithm is dynamically optimal, then so is one with $O(\log n)$ worst-case access
time. Closest to our approach are the \emph{simulation embeddings} of Levy and
Tarjan~\cite{DBLP:conf/soda/LevyT19,DBLP:journals/corr/abs-1907-06310}: from an execution of any BST algorithm on
$X$ they construct a supersequence of $X$ that splay trees execute at a cost at most a constant times
the cost of the execution. Hence splay trees are dynamically optimal if and only if they are
\emph{approximately monotone}, that is, removing accesses from a sequence increases the cost of splaying
it by at most a constant factor. Earlier, Harmon~\cite{Harmon06} gave such a construction for Greedy, and
Russo~\cite{DBLP:journals/tcs/Russo19} one for splay trees, which reduces their dynamic optimality to a
conjectured \emph{regular access bound}. We also pass from $X$ to a supersequence, but ours only repeats
accesses. An algorithm as in Theorem~\ref{thm:root} pays exactly $1$ for each repeat, so removing the
repeats cannot increase its cost and no monotonicity assumption is needed. In exchange, the
supersequence is cheap for the tortoise rather than for the algorithm, and the hypothesis that the
algorithm is competitive with the tortoise does the rest.

\paragraph{Normal forms for the offline algorithm.}
Several analyses first put $\OPT$ in a convenient form. Wilber~\cite{DBLP:journals/siamcomp/Wilber89} works with
offline algorithms that rotate each accessed key to the root, Lucas~\cite{Lucas88} gives canonical
forms for offline algorithms, and the geometric view~\cite{DBLP:conf/soda/DemaineHIKP09} replaces the tree by the set
of keys touched at each access. Chmel et al.~\cite{DBLP:journals/corr/abs-2607-18498} show that, at
a constant-factor cost, $\OPT$ may be assumed to keep depth $O(\log n)$, to be ribless, and to rotate
only at depth $O(1)$. This restricts where $\OPT$ rotates but not how often: it may still perform a
number of rotations proportional to its cost, many of them during a single access. The $t$-tortoise
adds a limit on the rate: at most one rotation in any $t$ accesses.

\section{Model}\label{sec:model}

The BST stores $n$ keys. There are no insertions or deletions, and thus we assume the keys are the
integers $1,\dots,n$. The algorithm executes a sequence of accesses $X=x_1,\dots,x_m$. We use the rotation-based BST model~\cite{DBLP:journals/siamcomp/Wilber89,DBLP:conf/soda/DemaineHIKP09}.
To execute an access to $x$, a pointer starts at the root and performs unit-cost operations: move to the
left child, to the right child or to the parent, or rotate the pointer's node with its parent. The
pointer must visit $x$. The access costs one plus the number of operations. An offline algorithm knows
$X$ and chooses its initial tree. $\OPT(X)$ is the minimum cost of an offline algorithm on $X$. For an
integer $t\ge1$, a \emph{$t$-tortoise} is an offline algorithm that performs at most one rotation in
total during any $t$ consecutive accesses, and only rotations of edges whose lower node has depth at
most $3$ (\emph{within distance three of the root}), and $\OPT_t(X)$ is the minimum cost of a $t$-tortoise on $X$.
For an algorithm $A$ and a BST $T$ on the keys, $A_T(X)$ is the cost of $A$ on $X$ when it starts
from the initial tree $T$. $A$ is \emph{$c$-competitive with} $\OPT$ (or $\OPT_t$) if there is a
function $f$ such that $A_T(X)\le c\cdot\OPT(X)+f(n)$ (or $A_T(X)\le c\cdot\OPT_t(X)+f(n)$) for every
initial tree $T$ and every $X$. The root has depth $0$.

We call an algorithm a \emph{move-to-root} algorithm if after every access the accessed key is the
root, and an access to a key which is already the root changes nothing and costs $1$. The algorithm
move-to-root of Allen and Munro~\cite{DBLP:journals/jacm/AllenM78} is an example. So are the minimally
self-adjusting BSTs of Chalermsook et al.~\cite{DBLP:conf/esa/ChalermsookG0MS15}, which rearrange only the
search path and make the accessed key the root, so that an access to the root changes nothing and
costs $1$; they include the local generalizations of splaying of
Subramanian~\cite{DBLP:journals/jal/Subramanian96} and of Georgakopoulos and
McClurkin~\cite{DBLP:journals/cj/GeorgakopoulosM04}. In particular, so are splay trees:

\begin{observation}\label{obs:splay}
Splay trees~\cite{DBLP:journals/jacm/SleatorT85} are a move-to-root algorithm.
\end{observation}
\begin{proof}
Splaying $x$ rotates $x$ up until it is the root, so after every access the accessed key is the root.
If $x$ is already the root, splaying performs no rotation, so the access changes nothing and costs $1$.
\end{proof}

We will find it useful to have a representation of access sequences which have repeated accesses to
the same elements. We write $X^{(K)}=x_1^{k_1}x_2^{k_2}\cdots x_m^{k_m}$, where $K=k_1,k_2,\dots,k_m$
and each $k_i$ is a positive integer, to represent the sequence where $x_1$ is accessed $k_1$ times
consecutively, then $x_2$ is accessed $k_2$ times consecutively, and so on. We call these $k_i$
accesses the \emph{run} of $x_i$.

Rotating a key to the root means rotating it with its parent until it is the root. For a BST $T$ and
keys $s,t,\dots,v$, let $\Root T{s,t,\dots,v}$ be the tree obtained from $T$ by rotating $s$ to the
root, then rotating $t$ to the root, and so on, ending with $v$. With an empty sequence,
$\Root T{}=T$.

Section~\ref{sec:simple} proves a simple relaxed case directly: any move-to-root BST algorithm, such as splay trees, against an adversary that rotates
once per access but is not restricted to rotating at distance at most three from the root; it can
rotate anywhere. This simple case captures the essence of our main idea; further sections expand upon
it using variants of largely known transformations. Section~\ref{sec:top} proves the facts about
tops of trees used in Section~\ref{sec:simple}, including a version of the rotation-distance bound in
which every rotation is near the root. Section~\ref{sec:tortoise} reuses the construction of
Section~\ref{sec:simple} to simulate $\OPT$ by a $t$-tortoise on a sequence with repeated accesses
(Theorem~\ref{thm:tortoise}). Section~\ref{sec:root} derives Theorem~\ref{thm:root} from this, and
Section~\ref{sec:any} derives Theorem~\ref{thm:any}.

\section{The simplest case: move-to-root algorithms and the turtle}\label{sec:simple}

This section proves a relaxed version of the main result, for move-to-root algorithms such as splay
trees (Observation~\ref{obs:splay}), as simply as possible. This captures our main idea; the other sections build upon it and generalize it by layering on variations of known results. The
adversary here is a \emph{turtle}: an offline algorithm that may perform at most one rotation per access
anywhere in the tree. Precisely, a turtle chooses its initial tree, and executes an access to $x$
by paying $1$ plus the current depth of $x$, and then, if it wishes, performs one rotation anywhere,
at cost $1$. Let $\OPT_{\mathrm{tur}}(X)$ be the minimum cost of a turtle on $X$.

\begin{restatable}{theorem}{thmsimple}\label{thm:simple}
Let $A$ be a move-to-root algorithm: after every access the accessed key is the root, and an access to
a key which is already the root changes nothing and costs $1$. If $A$ is $c$-competitive with the best
turtle, that is, there is a function $f$ such that $A_T(X)\le c\cdot\OPT_{\mathrm{tur}}(X)+f(n)$ for all $T$ and $X$, then $A$ is
$18c$-competitive with $\OPT$ with the same function $f$, that is,
\[
A_T(X)\le 18c\cdot\OPT(X)+f(n)\qquad\text{for all $T$ and $X$}.
\]
In particular, if $c=O(1)$, then $A$ is dynamically optimal.
\end{restatable}

By Observation~\ref{obs:splay}, Theorem~\ref{thm:simple} applies to splay trees. The proof has two
ingredients.
\begin{itemize}[nosep]
\item \emph{Repeats are free for move-to-root algorithms.} If we repeat each access of $X$ several
  times, $A$ pays only $1$ for each extra access.
\item \emph{With repeats, a turtle can follow $\OPT$.} If access $i$ is repeated about $|S_i|$ times,
  where $S_i$ is the set of nodes that $\OPT$ touches, a turtle can copy what $\OPT$ does, one
  rotation per access, at cost $O(1)$ per access.
\end{itemize}
Together: $A$ on $X$ costs at most $A$ on the longer sequence, which costs at most $c$ times the
best turtle on it, which costs $O(\OPT(X))$.

\paragraph{Ingredient 1: repeats.}

\begin{lemma}[repeats are free]\label{lem:splayrep}
Let $A$ be a move-to-root algorithm. For every sequence $K=k_1,\dots,k_m$ of integers $k_i\ge1$ and
every initial tree $T$,
\[
A_T(X^{(K)})\;=\;A_T(X)+\textstyle\sum_i(k_i-1)\;\ge\;A_T(X).
\]
\end{lemma}
\begin{proof}
After every access of $A$ the accessed key is the root, and an access to the root changes nothing and
costs $1$. Hence in $X^{(K)}$ every access except the first of each run costs $1$ and changes nothing,
and the first accesses of the runs cost exactly what $X$ costs.
\end{proof}

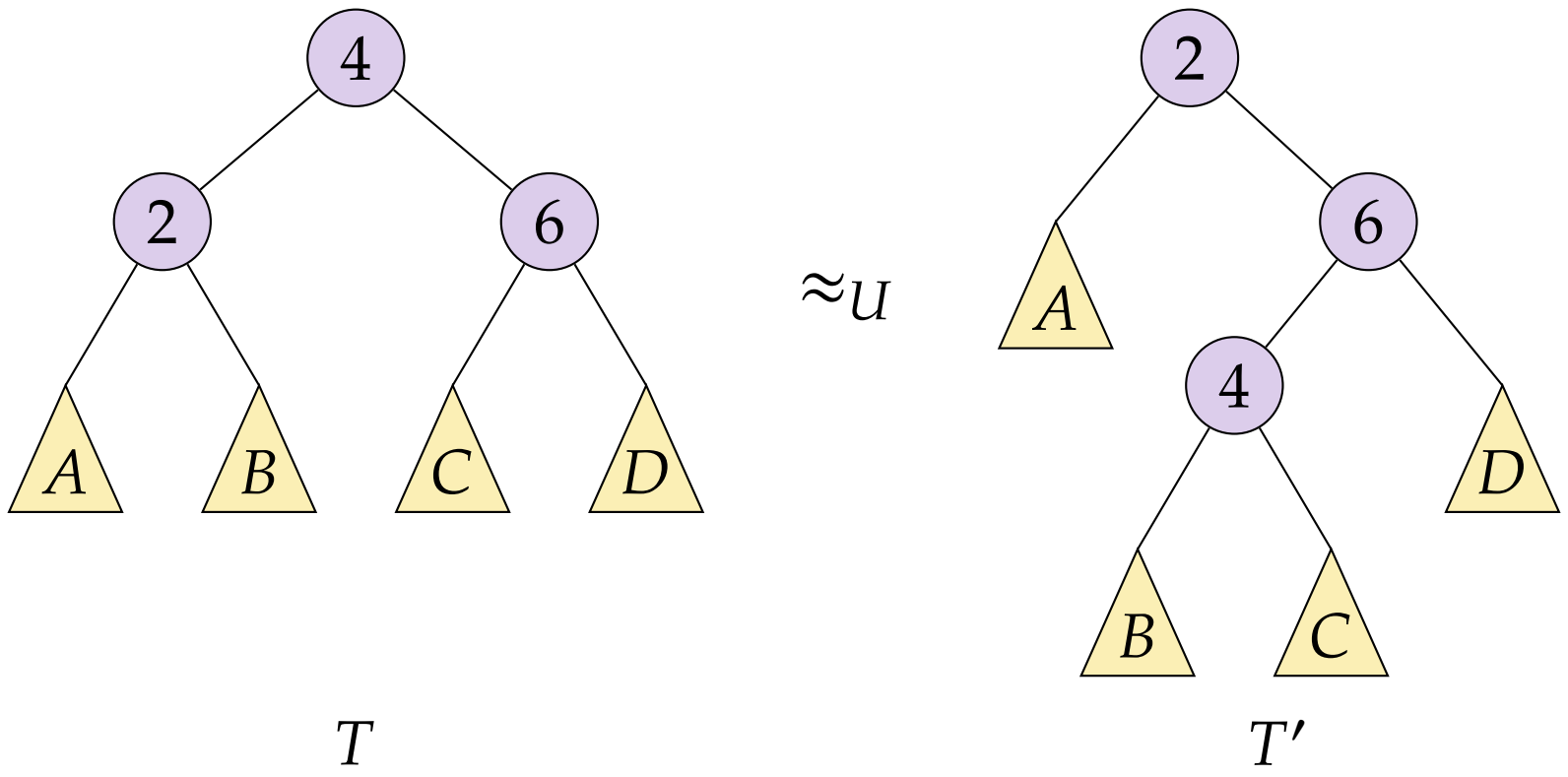
\begin{figure}[t]
\centering
\begin{tikzpicture}[
    unode/.style={circle,draw,fill=pastelpurple,minimum size=6.5mm,inner sep=0pt},
    every edge/.style={draw},
    level distance=10mm]
  \newcommand{\subtree}[2]{%
    \draw[fill=pastelyellow] (#1) -- ++(-0.38,-0.85) -- ++(0.76,0) -- cycle;
    \node at ($(#1)+(0,-0.58)$) {$#2$};}
  \begin{scope}
    \node[unode] (a4) at (0,0) {$4$};
    \node[unode] (a2) at (-1.3,-1.1) {$2$};
    \node[unode] (a6) at (1.3,-1.1) {$6$};
    \coordinate (aA) at (-1.95,-2.2);
    \coordinate (aB) at (-0.65,-2.2);
    \coordinate (aC) at (0.65,-2.2);
    \coordinate (aD) at (1.95,-2.2);
    \draw (a4) -- (a2) (a4) -- (a6) (a2) -- (aA) (a2) -- (aB) (a6) -- (aC) (a6) -- (aD);
    \subtree{aA}{A}\subtree{aB}{B}\subtree{aC}{C}\subtree{aD}{D}
    \node at (0,-4.6) {$T$};
  \end{scope}
  \node at (3.3,-1.6) {\large$\eqv U$};
  \begin{scope}[xshift=6.2cm]
    \node[unode] (b2) at (-0.6,0) {$2$};
    \node[unode] (b6) at (0.6,-1.1) {$6$};
    \node[unode] (b4) at (-0.3,-2.2) {$4$};
    \coordinate (bA) at (-1.5,-1.1);
    \coordinate (bD) at (1.5,-2.2);
    \coordinate (bB) at (-0.95,-3.3);
    \coordinate (bC) at (0.35,-3.3);
    \draw (b2) -- (bA) (b2) -- (b6) (b6) -- (b4) (b6) -- (bD) (b4) -- (bB) (b4) -- (bC);
    \subtree{bA}{A}\subtree{bB}{B}\subtree{bC}{C}\subtree{bD}{D}
    \node at (0,-4.6) {$T'$};
  \end{scope}
\end{tikzpicture}
\caption{The set $U=\{2,4,6\}$ (purple) is top-closed in both $T$ and $T'$, and
$T-U=T'-U=\{A,B,C,D\}$, where $A$, $B$, $C$, $D$ hold the keys below $2$, between $2$ and $4$, between
$4$ and $6$, and above $6$. Hence $T\eqv U T'$: the two trees differ only in the shape of the top part
$U$, and each subtree of $T-U$ hangs from the unique empty child slot of the $U$-part whose key range
contains it. By contrast, $\{2,6\}$ is not top-closed in $T$, since it is not connected and does not
include the root $4$.}
\label{fig:top}
\end{figure}

\paragraph{Tops of trees.}
A set $U$ of keys is \emph{top-closed} in a BST $T$ if it is empty or it is a connected set of nodes
of $T$ that includes the root. Let $T-U$ be the set
of maximal subtrees of $T$ that avoid $U$. If $U$ is top-closed in both $T$ and $T'$ and $T-U=T'-U$, we
write $T\eqv U T'$ and say that $T'$ is a \emph{reshaping} of $T$ on $U$: the two trees differ only in
the shape of the top part $U$ (Figure~\ref{fig:top}). Given $U$ and $T-U$, a tree in which $U$ is
top-closed is determined by its shape on $U$, since each tree of $T-U$ must hang from the unique empty
child slot of the $U$-part whose key range contains it. We use three facts.
\begin{enumerate}[label=(F\arabic*),nosep,leftmargin=*]
\item \emph{An access reshapes only what it touches} (Lemma~\ref{lem:touched}). If an access starts
  with tree $T$ and ends with tree $T'$, and its pointer visits (\emph{touches}) the set $S$ of keys,
  then $S$ contains the accessed key, $T\eqv S T'$, and the access costs at least $|S|$.
\item \emph{Reshapings combine} (Lemma~\ref{lem:rearr}). $\eqv U$ is an equivalence relation. A
  reshaping on $U$ is also a reshaping on any larger top-closed set. If $T\eqv U T'\eqv V T''$, then
  $T\eqv{U\cup V}T''$. Rotating an edge with both ends in a top-closed set $U$ is a reshaping on $U$;
  so if $U$ is top-closed in $T$ and contains the keys $s,\dots,v$, then $\Root T{s,\dots,v}\eqv U T$.
  If $T\eqv W T'$ and both have root $r$, then the left subtree of $r$ in $T'$ is a reshaping of the
  left subtree in $T$ on the keys of $W$ less than $r$, and similarly on the right.
\item \emph{Reshaping takes few rotations.} If $T\eqv W T'$, then at most $2|W|$ rotations, each of an
  edge with both ends in $W$, turn $T$ into $T'$.
\end{enumerate}
(F1) and (F2) are elementary and proved in Section~\ref{sec:top}. (F3) is the classical bound on rotation distance:
any two BSTs on the same $w$ keys are at most $2w-2$ rotations apart (Culik and
Wood~\cite{DBLP:journals/ipl/CulikW82}; Sleator, Tarjan and Thurston~\cite{STT88} improve this to $2w-6$ for $w\ge 11$,
which is tight~\cite{Pournin14}), applied to the shape of $W$.

\paragraph{Ingredient 2: the turtle.}

\begin{lemma}[a turtle can follow $\OPT$]\label{lem:turtle}
For every $X$ there is a sequence $K=k_1,\dots,k_m$ of integers $k_i\ge1$ with
$\OPT_{\mathrm{tur}}(X^{(K)})\le18\,\OPT(X)$.
\end{lemma}

\paragraph{Proof idea.}
We want every access of the turtle to cost $O(1)$. The turtle keeps the key $x_i$ currently being
accessed at its root, so each access in the run of $x_i$ costs $1$ plus at most one rotation. The
difficulty is the switch from one run to the next. The first access to $x_{i+1}$ must also be cheap,
and the turtle cannot prepare for it by a burst of rotations, since it gets only one rotation per
access. So when the run of $x_i$ ends, $x_{i+1}$ must already be within depth $1$: while $x_i$ is the
root, $x_{i+1}$ must be a child of the root. Then the first access to $x_{i+1}$ costs $2$, and its one
rotation lifts $x_{i+1}$ to the root, which starts the next run in the same situation.

The repeats are what make this possible. Each of the $k_i$ accesses in the run of $x_i$ brings one
rotation, and the turtle spends them, below the root $x_i$, to turn its tree into $\OPT$'s tree after
access $i$, adjusted so that $x_i$ is the root and $x_{i+1}$ is its child. This adjusted tree differs
from the turtle's tree only on the keys touched by $\OPT$ in accesses $i-1$, $i$ and $i+1$, so by
(F3) it can be reached with a number of rotations proportional to the number of touched keys. We choose
$k_i$ large enough for these rotations; then the total number of accesses, and so the turtle's cost,
is $O(\OPT(X))$.

\paragraph{Setup.}
Fix an optimal execution on $X$: $T_0$ is its initial tree, $T_i$ its tree after access $i$, and
$S_i$ the set of keys it touches during access $i$. By (F1), $x_i\in S_i$, $T_{i-1}\eqv{S_i}T_i$, and
$\sum_i|S_i|\le\OPT(X)$. Put $S_0=S_{m+1}=\emptyset$ and $W_i=S_{i-1}\cup S_i\cup S_{i+1}$. Each $S_j$
lies in at most three of the sets $W_i$.

We define two sequences of BSTs on the keys. For $1\le i\le m$, the tree $M_i$ is $\OPT$'s tree after
access $i$ with the next key and then the current key rotated to the root, and the tree $F_i$ is
$M_{i-1}$ with $x_i$ rotated to the root:
\[
M_i=\Root{T_i}{x_{i+1},x_i},\qquad F_i=\Root{M_{i-1}}{x_i},
\]
where $M_0=T_0$ and $x_{m+1}$ is omitted, so that $M_m=\Root{T_m}{x_m}$. The root of $M_i$ is $x_i$,
and if $x_{i+1}\ne x_i$ then $x_{i+1}$ is a child of the root, since the last rotation that brings
$x_i$ to the root lifts it above $x_{i+1}$. So for $i\ge2$ the tree $F_i$ arises from $M_{i-1}$ by at
most one rotation, of the edge between $x_i$ and the root. Every $F_i$ has root $x_i$.

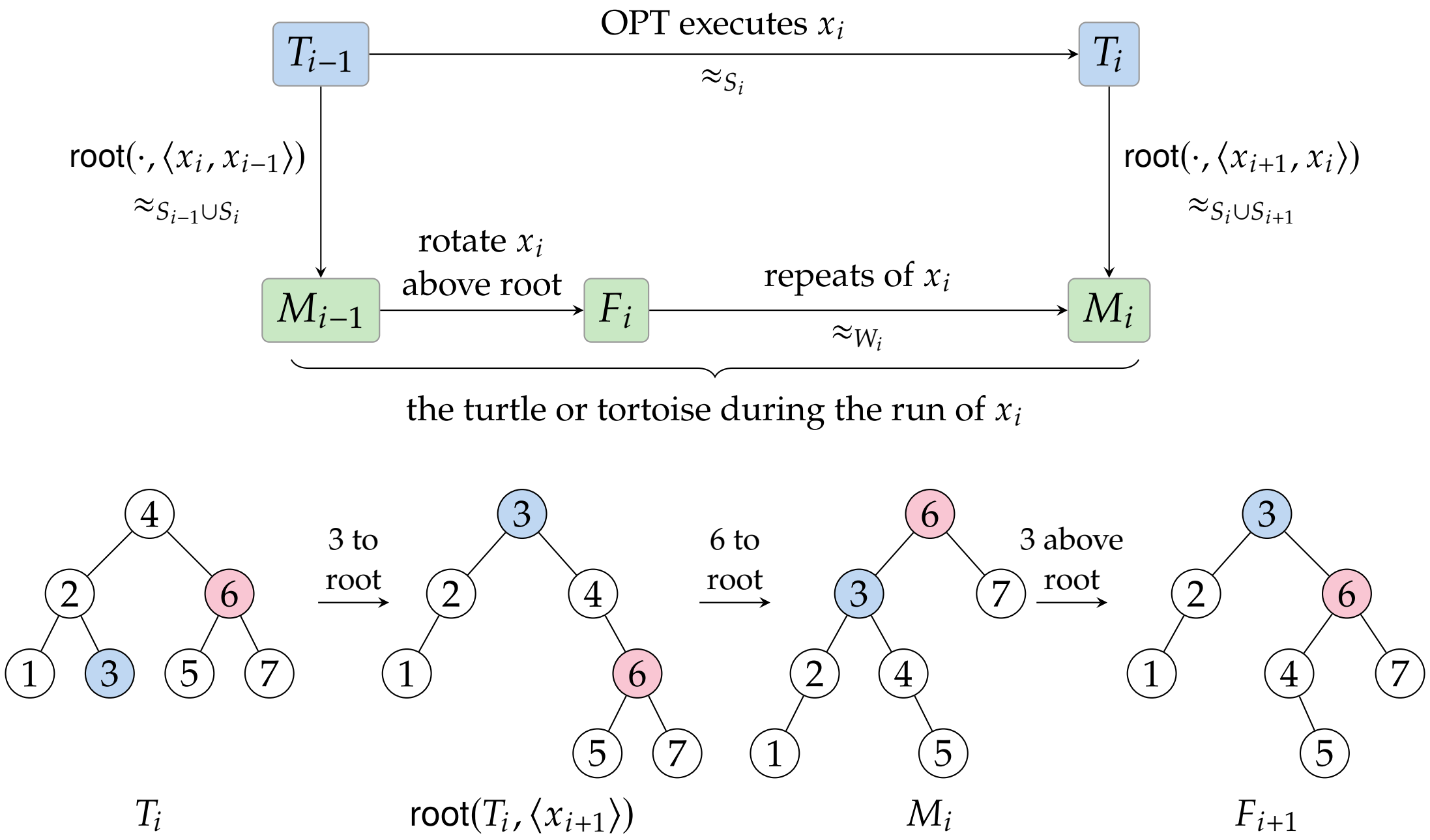
\begin{figure}[t]
\centering
\begin{tikzpicture}[
    box/.style={inner sep=4pt,rounded corners=2pt,draw=black!40},
    opt/.style={box,fill=pastelblue},
    tur/.style={box,fill=pastelgreen},
    lab/.style={font=\footnotesize,align=center},
    >=stealth]
  \node[opt] (Tp) at (0,0) {$T_{i-1}$};
  \node[opt] (T)  at (8,0) {$T_i$};
  \node[tur] (Mp) at (0,-2.6) {$M_{i-1}$};
  \node[tur] (F)  at (3,-2.6) {$F_i$};
  \node[tur] (M)  at (8,-2.6) {$M_i$};
  \draw[->] (Tp) -- node[lab,above] {$\OPT$ executes $x_i$} node[lab,below] {$\eqv{S_i}$} (T);
  \draw[->] (Tp) -- node[lab,left] {$\mathsf{root}(\cdot,\langle x_i,x_{i-1}\rangle)$\\[1pt]
    $\eqv{S_{i-1}\cup S_i}$} (Mp);
  \draw[->] (T) -- node[lab,right] {$\mathsf{root}(\cdot,\langle x_{i+1},x_i\rangle)$\\[1pt]
    $\eqv{S_i\cup S_{i+1}}$} (M);
  \draw[->] (Mp) -- node[lab,above] {rotate $x_i$\\above root} (F);
  \draw[->] (F) -- node[lab,above] {repeats of $x_i$} node[lab,below] {$\eqv{W_i}$} (M);
  \draw[decorate,decoration={brace,mirror,amplitude=5pt}] (-0.3,-3.1) -- (8.3,-3.1)
    node[midway,below=6pt,lab] {the turtle or tortoise during the run of $x_i$};
\end{tikzpicture}

\bigskip

\begin{tikzpicture}[
    scale=0.9,transform shape,
    nd/.style={circle,draw,minimum size=5.5mm,inner sep=0pt},
    xi/.style={nd,fill=pastelpink},
    xn/.style={nd,fill=pastelblue},
    lab/.style={font=\footnotesize,align=center},
    >=stealth]
  \begin{scope}
    \node[nd] (a4) at (0,0) {$4$};
    \node[nd] (a2) at (-0.9,-0.9) {$2$};
    \node[xi] (a6) at (0.9,-0.9) {$6$};
    \node[nd] (a1) at (-1.35,-1.8) {$1$};
    \node[xn] (a3) at (-0.45,-1.8) {$3$};
    \node[nd] (a5) at (0.45,-1.8) {$5$};
    \node[nd] (a7) at (1.35,-1.8) {$7$};
    \draw (a4)--(a2) (a4)--(a6) (a2)--(a1) (a2)--(a3) (a6)--(a5) (a6)--(a7);
    \node at (0,-3.4) {$T_i$};
  \end{scope}
  \draw[->] (1.9,-1) -- node[lab,above] {$3$ to\\root} (2.7,-1);
  \begin{scope}[xshift=4.2cm]
    \node[xn] (b3) at (0,0) {$3$};
    \node[nd] (b2) at (-0.8,-0.9) {$2$};
    \node[nd] (b1) at (-1.3,-1.8) {$1$};
    \node[nd] (b4) at (0.8,-0.9) {$4$};
    \node[xi] (b6) at (1.3,-1.8) {$6$};
    \node[nd] (b5) at (0.85,-2.7) {$5$};
    \node[nd] (b7) at (1.75,-2.7) {$7$};
    \draw (b3)--(b2) (b2)--(b1) (b3)--(b4) (b4)--(b6) (b6)--(b5) (b6)--(b7);
    \node at (0,-3.4) {$\mathsf{root}(T_i,\langle x_{i+1}\rangle)$};
  \end{scope}
  \draw[->] (6.2,-1) -- node[lab,above] {$6$ to\\root} (7.0,-1);
  \begin{scope}[xshift=8.8cm]
    \node[xi] (c6) at (0,0) {$6$};
    \node[xn] (c3) at (-0.8,-0.9) {$3$};
    \node[nd] (c7) at (0.8,-0.9) {$7$};
    \node[nd] (c2) at (-1.3,-1.8) {$2$};
    \node[nd] (c4) at (-0.3,-1.8) {$4$};
    \node[nd] (c1) at (-1.75,-2.7) {$1$};
    \node[nd] (c5) at (0.15,-2.7) {$5$};
    \draw (c6)--(c3) (c6)--(c7) (c3)--(c2) (c3)--(c4) (c2)--(c1) (c4)--(c5);
    \node at (0,-3.4) {$M_i$};
  \end{scope}
  \draw[->] (10.0,-1) -- node[lab,above] {$3$ above\\root} (10.8,-1);
  \begin{scope}[xshift=12.6cm]
    \node[xn] (d3) at (0,0) {$3$};
    \node[nd] (d2) at (-0.8,-0.9) {$2$};
    \node[nd] (d1) at (-1.3,-1.8) {$1$};
    \node[xi] (d6) at (0.9,-0.9) {$6$};
    \node[nd] (d4) at (0.25,-1.8) {$4$};
    \node[nd] (d5) at (0.65,-2.7) {$5$};
    \node[nd] (d7) at (1.5,-1.8) {$7$};
    \draw (d3)--(d2) (d2)--(d1) (d3)--(d6) (d6)--(d4) (d4)--(d5) (d6)--(d7);
    \node at (0,-3.4) {$F_{i+1}$};
  \end{scope}
\end{tikzpicture}
\caption{Top: how the trees are related. The top row (blue) is the optimal execution; the bottom row (green) is the
turtle of Section~\ref{sec:simple} or the tortoise of Section~\ref{sec:tortoise}. Every arrow rearranges only a top-closed set, shown below or beside it, and $W_i=S_{i-1}\cup
S_i\cup S_{i+1}$. The turtle or tortoise reaches $F_i$ from $M_{i-1}$ with at most one rotation at the start of the run of
$x_i$, and then turns $F_i$ into $M_i$ slowly, during the repeats of $x_i$. Bottom: an example with
$x_i=6$ (pink) and $x_{i+1}=3$ (blue). In $M_i$ the root is $x_i$ and $x_{i+1}$ is its child, so a
single rotation at the start of the next run gives $F_{i+1}$, whose root is $x_{i+1}$.}
\label{fig:tortoise}
\end{figure}

Both the turtle below and the tortoise of Section~\ref{sec:tortoise} keep $x_i$ at their root during
the run of $x_i$. They enter the run with the tree $M_{i-1}$, reach $F_i$ with the first access, and
turn $F_i$ into $M_i$ during the remaining accesses (Figure~\ref{fig:tortoise}). The next lemma says that
this last step only reshapes $W_i$.

\begin{lemma}\label{lem:block}
For every $i$, $F_i\eqv{W_i}M_i$.
\end{lemma}
\begin{proof}
The set $S_{i-1}\cup S_i$ is top-closed in $T_{i-1}$, since $T_{i-2}\eqv{S_{i-1}}T_{i-1}\eqv{S_i}T_i$,
and it contains $x_{i-1}$ and $x_i$. As $F_i=\Root{T_{i-1}}{x_i,x_{i-1},x_i}$ (and
$F_1=\Root{T_0}{x_1}$), (F2) gives $F_i\eqv{S_{i-1}\cup S_i}T_{i-1}$. In the same way $S_i\cup S_{i+1}$
is top-closed in $T_i$ and contains $x_i$ and $x_{i+1}$, so $T_i\eqv{S_i\cup S_{i+1}}M_i$. Combining
\[
F_i\;\eqv{S_{i-1}\cup S_i}\;T_{i-1}\;\eqv{S_i}\;T_i\;\eqv{S_i\cup S_{i+1}}\;M_i
\]
by (F2) gives $F_i\eqv{W_i}M_i$.
\end{proof}

\begin{proof}[Proof of Lemma~\ref{lem:turtle}]
Use the setup above, and take
\[
k_i=2|W_i|-1,
\]
so in $X^{(K)}$ the run of $x_i$ has $2|W_i|-1$ accesses. The turtle starts from $F_1$ and keeps
this invariant: when the run of $x_i$ begins, its tree is $M_{i-1}$ (or $F_1$ if $i=1$).
\begin{enumerate}[label=(\arabic*),nosep]
\item \emph{First access.} The key $x_i$ has depth at most $1$. The turtle pays at most $2$ and, if
  $x_i$ is not the root, rotates it above the root, at cost $1$. The tree is now $F_i$.
\item \emph{Each further access.} $F_i$ and $M_i$ both have root $x_i$, and $F_i\eqv{W_i}M_i$ by
  Lemma~\ref{lem:block}. By (F2) and (F3), applied to the left and the right subtree of $x_i$, at most
  $2(|W_i|-1)$ rotations inside these subtrees turn $F_i$ into $M_i$. None of them moves the root
  $x_i$. The turtle pays $1$ for the access to its root and performs one of these rotations, at cost
  $1$; once $M_i$ is reached, the remaining accesses perform none.
\end{enumerate}
So the $k_i=1+2(|W_i|-1)$ accesses of the run suffice, each costing at most $3$, and the run ends with
the tree $M_i$, which keeps the invariant. Since each $S_j$ lies in at most three sets $W_i$,
\[
\textstyle\sum_ik_i\le2\sum_i|W_i|\le6\sum_j|S_j|\le6\,\OPT(X),
\qquad\text{hence}\qquad \OPT_{\mathrm{tur}}(X^{(K)})\le3\sum_ik_i\le18\,\OPT(X).\qedhere
\]
\end{proof}

\thmsimple*
\begin{proof}
Let $X$ be any sequence and $T$ any initial tree, and take $K$ from Lemma~\ref{lem:turtle}. Then
\[
\underbrace{A_T(X)\le
  \mathrlap{\overbrace{\phantom{A_T(X^{(K)})\le c\cdot\OPT_{\mathrm{tur}}(X^{(K)})+f(n)}}^{\text{hypothesis of the theorem}}}
  A_T(X^{(K)})}_{\text{Lemma~\ref{lem:splayrep}}}
\le
\underbrace{c\cdot\OPT_{\mathrm{tur}}(X^{(K)})+f(n)\le18c\cdot\OPT(X)+f(n)}_{\text{Lemma~\ref{lem:turtle}}}.\qedhere
\]
\end{proof}

A turtle can simulate a $1$-tortoise at a constant factor in cost, and
it may also rotate anywhere without paying to reach the rotated edge. So competing with turtles is
a stronger hypothesis than competing with $1$-tortoises, and Theorem~\ref{thm:simple} is weaker than
Theorem~\ref{thm:root} with $t=1$. Sections~\ref{sec:top}--\ref{sec:root} prove the version for
tortoises, where every rotation is near the root, and handle $t>1$, where the tortoise may rotate only once
every $t$ accesses.

\section{Proofs of the facts about tops}\label{sec:top}

This section proves (F1) and (F2), and the variant of (F3) that the tortoise needs, in which every
rotation is near the root. All three are elementary or known; we include short proofs in our notation.
Lemma~\ref{lem:rearr} is (F2).

\begin{lemma}\label{lem:rearr}
\begin{enumerate}[label=(\alph*),nosep]
\item $\eqv U$ is an equivalence relation.
\item If $T\eqv U T'$ and $V\supseteq U$ is top-closed in $T$, then $V$ is top-closed in $T'$ and
  $T\eqv V T'$.
\item If $T\eqv U T'\eqv V T''$, then $T\eqv{U\cup V}T''$.
\item Rotating an edge with both ends in a top-closed set $U$ turns $T$ into some $T'\eqv U T$. In
  particular, if $U$ is top-closed in $T$ and contains the keys $s,\dots,v$, then
  $\Root T{s,\dots,v}\eqv U T$.
\item If $T\eqv W T'$ and both have root $r$, then their left subtrees $L,L'$ satisfy
  $L\eqv{W_<}L'$, where $W_<=\{w\in W:w<r\}$. The same holds on the right.
\end{enumerate}
\end{lemma}
\begin{proof}
(a) is clear. (b) Every $v\in V\setminus U$ lies in a tree $\tau$ of $T-U$, and $V\cap\tau$ is
top-closed in $\tau$. In $T'$ the same $\tau$ hangs from a node of $U$, so $V$ is top-closed in $T'$.
Both $T-V$ and $T'-V$ arise from $T-U$ by deleting $V\cap\tau$ from each $\tau$. (c) $U\cup V$ is
top-closed in $T'$. By (b), $T\eqv{U\cup V}T'$ and $T'\eqv{U\cup V}T''$. (d) Rotating the edge from $u$
up to $v$ changes child pointers only at $u$, at $v$ and at the parent of $v$, all of which lie in $U$.
The subtree passed from $u$ to $v$ keeps its contents. So $U$ stays top-closed and $T-U$ is unchanged.
Rotating a key of $U$ to the root rotates only edges on its path, which lies in $U$; since $U$ stays
top-closed, this applies to each key in turn, and (a) combines the steps. (e) If $W=\emptyset$ then $T=T'$. Otherwise $r\in W$, $W_<$ is
top-closed in $L$ and in $L'$, and $L-W_<$ and $L'-W_<$ both consist of the trees of $T-W$ with keys
less than $r$.
\end{proof}

A rearrangement of the top part can be carried out entirely at the top. For whole trees this is the
restricted rotation distance bound of Cleary~\cite{DBLP:journals/ipl/Cleary02} and of Cleary and
Taback~\cite{DBLP:journals/ipl/ClearyT03}: any $n$-node BST can be turned into
any other on the same keys by $O(n)$ rotations near the root. We use the version of Chmel et
al.~\cite[Lemma~39]{DBLP:journals/corr/abs-2607-18498}, which uses at most $4n-4$ rotations, each of an edge whose lower node
has depth at most $2$. Applying it to the top part, as in~\cite[Appendix~C.4]{DBLP:journals/corr/abs-2607-18498}, gives the
following.

\begin{lemma}\label{lem:rebuild}
If $T\eqv W T'$, then $T$ can be turned into $T'$ by at most $4|W|$ rotations, each of an edge whose
lower node has depth at most $2$.
\end{lemma}
\begin{proof}
Assume $W\neq\emptyset$, and let $T_W$ and $T'_W$ be the trees that $T$ and $T'$ induce on $W$. By
\cite[Lemma~39]{DBLP:journals/corr/abs-2607-18498}, $T_W$ can be turned into $T'_W$ by at most $4|W|-4$ rotations whose lower
nodes have depth at most $2$. Perform the same rotations on $T$. Since $W$ is top-closed, each of them is
of an edge with both ends in $W$, and depths in $T_W$ are depths in $T$. By Lemma~\ref{lem:rearr}(d)
every intermediate tree is $\eqv W T$. The final tree has shape $T'_W$ on $W$ and is $\eqv W T'$, so it
is $T'$.
\end{proof}

The next lemma is the standard fact that an access touches a top-closed set and may rearrange only
that set~\cite{DBLP:conf/soda/DemaineHIKP09,DBLP:conf/stoc/Berendsohn0O24}. We include a proof in our notation.

\begin{lemma}\label{lem:touched}
Let an algorithm execute an access starting from tree $T$ and ending with tree $T'$, and let $S$ be the
set of keys its pointer visits. Then $S$ contains the accessed key, $T\eqv S T'$, and the access costs at
least $|S|$.
\end{lemma}
\begin{proof}
At any time the visited set $V$ is top-closed and the current tree is $\eqv V T$. A move either goes to
a visited parent or adds a child of a visited node, so Lemma~\ref{lem:rearr}(b) applies. A rotation is
of an edge between two visited nodes, so Lemma~\ref{lem:rearr}(d) and (a) apply. Every visit after the
first is paid for by a move.
\end{proof}

\section{Simulating OPT by a tortoise}\label{sec:tortoise}

We now replace the turtle of Section~\ref{sec:simple} by a $t$-tortoise. We use the optimal
execution $T_0,\dots,T_m$, the sets $S_i$ and $W_i$, and the trees $M_i$ and $F_i$ of
Section~\ref{sec:simple}. As there, the tortoise keeps $x_i$ at its root during the run of $x_i$ and
turns $F_i$ into $M_i$ (Lemma~\ref{lem:block}). Two things change. The tortoise must rotate near its
root, so we use Lemma~\ref{lem:rebuild} instead of (F3), with $4|W|$ instead of $2|W|$ rotations. And
it may rotate only once every $t$ accesses, so each run is $t$ times longer.

\begin{theorem}\label{thm:tortoise}
For every $X$ and every integer $t\ge1$ there is a sequence $K=k_1,\dots,k_m$ of integers $k_i\ge t$, all multiples of $t$, with
$\sum_ik_i\le12t\,\OPT(X)$, such that $X^{(K)}$ has a $t$-tortoise execution in which every access costs
at most $5$ and at most $12\,\OPT(X)$ accesses cost more than $1$. In it, every access is to the root,
except possibly the first access of each run, which is to a child of the root. Rotations occur only
during accesses whose position in $X^{(K)}$ is $1$ modulo $t$, and every rotation is of an edge whose
lower node has depth at most $3$.
\end{theorem}
\begin{proof}
Let $r_i=1+4(|W_i|-1)$, which is at least $1$ because $x_i\in S_i$, and let $k_i=t\,r_i$. Number the
accesses of the run of $x_i$ from $1$ to $k_i$. Since every $k_i$ is a multiple of $t$, the accesses
numbered $1,1+t,\dots,1+(r_i-1)t$ in each run are exactly the accesses of $X^{(K)}$ whose position is
$1$ modulo $t$. We call them \emph{active}. The tortoise rotates only during active accesses, at most once
each and only within distance three of its root (see below), so it is a $t$-tortoise. It starts from $F_1$ and keeps this invariant: when the run of $x_i$
begins, its tree is $M_{i-1}$ (or $F_1$ if $i=1$).
\begin{itemize}[nosep]
\item \emph{First access of the run.} If $i\ge2$ and $x_i\ne x_{i-1}$, the key $x_i$ is a child of the
  root. The pointer moves to it and rotates it above the root, at cost $3$. The tree is now $F_i$.
  Otherwise $x_i$ is already the root, the tree is $F_i$, and the access costs $1$.
\item \emph{The other $r_i-1$ active accesses.} By Lemma~\ref{lem:block} and Lemma~\ref{lem:rearr}(e),
  the left subtrees of $x_i$ in $F_i$ and $M_i$ are related by $\eqv{W_<}$, and the right subtrees by
  $\eqv{W_>}$, where $W_<$ and $W_>$ are the keys of $W_i$ less than and greater than $x_i$, so
  $|W_<|+|W_>|=|W_i|-1$. By Lemma~\ref{lem:rebuild}, at most $4(|W_i|-1)=r_i-1$
  rotations inside these two subtrees turn $F_i$ into $M_i$. Each is of an edge whose lower node has
  depth at most $3$, and none moves the root $x_i$. The tortoise performs one of them per active access.
  The pointer starts at the root, which is the accessed key, walks down at most three steps and
  rotates, at cost at most $5$. Active accesses left over cost $1$.
\item \emph{Inactive accesses} are to the root $x_i$, change nothing, and cost $1$.
\end{itemize}
At the end of the run the tree is $M_i$, so the invariant holds. Each $S_j$ lies in at most three of the
sets $W_i$, so
\[
\textstyle\sum_ir_i\le4\sum_i|W_i|\le12\sum_j|S_j|\le12\,\OPT(X).
\]
Hence $\sum_ik_i=t\sum_ir_i\le12t\,\OPT(X)$, and only the $\sum_ir_i\le12\,\OPT(X)$ active accesses can
cost more than $1$.
\end{proof}

\section{Algorithms that move the accessed key to the root}\label{sec:root}

\thmroot*
\begin{proof}
Take $X'=X^{(K)}$ from Theorem~\ref{thm:tortoise}. Then $\OPT_t(X')\le\sum_ik_i+4\cdot12\,\OPT(X)\le
(12t+48)\OPT(X)$. By Lemma~\ref{lem:splayrep} and the hypothesis on $A$, for every initial tree $T$,
\[
A_T(X)\le A_T(X')\le c\cdot\OPT_t(X')+f(n)\le(12t+48)c\cdot\OPT(X)+f(n).\qedhere
\]
\end{proof}

Call $Y$ \emph{$t$-tortoise-easy} if it has a $t$-tortoise execution in which every access costs at most
$5$ and every access is to the root or a child of the root, as given by Theorem~\ref{thm:tortoise}.

\begin{corollary}\label{cor:equiv}
Let $A$ be a move-to-root algorithm, and let $t\ge1$. If $A$ is $c$-competitive with $\OPT$, that is,
there is a function $f$ such that $A_T(X)\le c\cdot\OPT(X)+f(n)$ for all $T$ and $X$, then
$A_T(Y)\le5c|Y|+f(n)$ for all initial trees $T$ and all $t$-tortoise-easy $Y$. Conversely, if there is
a function $f$ such that
$A_T(Y)\le\alpha|Y|+f(n)$ for all $T$ and all $t$-tortoise-easy $Y$, then $A$ is $12t\alpha$-competitive
with $\OPT$ with the same function $f$. In particular, $A$ is dynamically optimal if and only if there is a
function $f$ such that $A_T(Y)=O(|Y|)+f(n)$ for all $T$
and all $1$-tortoise-easy $Y$.
\end{corollary}
\begin{proof}
If $Y$ is $t$-tortoise-easy then $\OPT(Y)\le5|Y|$, which gives the first statement. Conversely, take $K$
from Theorem~\ref{thm:tortoise}. Then $X^{(K)}$ is $t$-tortoise-easy and $|X^{(K)}|\le12t\,\OPT(X)$, so by
Lemma~\ref{lem:splayrep}
\[
A_T(X)\le A_T(X^{(K)})\le\alpha|X^{(K)}|+f(n)\le12t\alpha\,\OPT(X)+f(n).\qedhere
\]
\end{proof}

\section{Any algorithm can move the accessed key to the root}\label{sec:any}

The next lemma is essentially known. Chmel et al.~\cite[Lemma~37]{DBLP:journals/corr/abs-2607-18498} convert any BST
algorithm, at a factor $2$ in cost, into one in which the accessed key is the root at the time of the
access; their algorithm rotates the key to the root and afterwards undoes these rotations, so the key
does not stay at the root and a repeated access is not free. The rebuilding step below is the argument
of~\cite[Appendix~C.4]{DBLP:journals/corr/abs-2607-18498}, which they apply to $\OPT$. We need the version in which the
accessed key stays at the root, repeats cost $1$ and change nothing, and the algorithm stays online.

\begin{lemma}\label{lem:mtr}
For every BST algorithm $A$ there is an algorithm $A^*$ that moves the accessed key to the root, is
online if $A$ is, and satisfies $A^*_T(Y)\le\beta A_T(Y)$ for every initial tree $T$ and every $Y$, where
$\beta$ is an absolute constant.
\end{lemma}
\begin{proof}
Let $A$ be any BST algorithm, online or not, on a sequence $Y=y_1,\dots,y_M$. Let $T_0$ be its initial
tree, $T_j$ its tree after access $j$, and $S_j$ the set of keys it visits during access $j$. By
Lemma~\ref{lem:touched}, $T_{j-1}\eqv{S_j}T_j$ and access $j$ costs $A$ at least $|S_j|$. Call access
$j$ a \emph{repeat} if $j>1$ and $y_j=y_{j-1}$.

The algorithm $A^*$ simulates $A$ and starts from the same tree. It does nothing on a repeat, at cost
$1$. Let $j$ be a non-repeat and $j_0<j$ the previous non-repeat ($j_0=0$ if there is none, with
$S_0=\emptyset$). Before access $j$ the tree of $A^*$ is
$\Root{T_{j_0}}{y_{j_0}}$ (just $T_0$ if $j_0=0$), and after it the tree is $\Root{T_j}{y_j}$. So $A^*$ moves the accessed key to
the root, and it is online if $A$ is.

To pay for access $j$, let $U=S_{j_0}\cup S_{j_0+1}\cup\dots\cup S_j$. The set $S_{j_0}$ is
top-closed in $T_{j_0}$ and contains $y_{j_0}$, and $S_j$ is top-closed in $T_j$ and contains $y_j$, so
by Lemma~\ref{lem:rearr}(d)
\[
\Root{T_{j_0}}{y_{j_0}}\;\eqv{S_{j_0}}\;T_{j_0}\;\eqv{S_{j_0+1}\cup\dots\cup S_j}\;T_j\;\eqv{S_j}\;\Root{T_j}{y_j},
\]
where the middle step is Lemma~\ref{lem:rearr}(c). By (a) and (c), $\Root{T_{j_0}}{y_{j_0}}\eqv
U\Root{T_j}{y_j}$. Now $A^*$ walks from the root
to $y_j\in U$ and back, inside the top-closed set $U$, at cost at most $2|U|$. It then applies the at
most $4|U|$ rotations of Lemma~\ref{lem:rebuild}. Each has its lower node at depth at most $2$, so it
costs $O(1)$ pointer operations. So access $j$ costs $A^*$ at most $O(|U|)$. Each $S_l$ is charged by
at most two non-repeats, hence
\[
A^*_{T_0}(Y)=O\Big(\textstyle\sum_j|S_j|\Big)+M=O(A_{T_0}(Y)).\qedhere
\]
\end{proof}

\thmany*
\begin{proof}
Let $A^*$ be given by Lemma~\ref{lem:mtr}. It is online, moves the accessed key to the root, and is
$\beta c$-competitive with the best offline $t$-tortoise. By Theorem~\ref{thm:root} it is
$(12t+48)\beta c$-competitive with $\OPT$.
\end{proof}

The conclusion of Theorem~\ref{thm:any} is about $A^*$, not $A$. Nothing forces $A_T(X)=O(A^*_T(X))$: on a
repeated access $A$ may do work that $A^*$ skips, and within an access $A$ may waste operations.

\section{Remarks}

\paragraph{Initial tree.}
Offline algorithms choose their initial tree, as in~\cite{DBLP:journals/corr/abs-2607-18498}. Suppose instead the tortoise must
start from a given tree $T_0$, and $\OPT$ starts from $T_0$ as well. Let $d\le n$ be the depth of $x_1$
in $T_0$ and $P$ its path, so $T_0\eqv P F_1$ by Lemma~\ref{lem:rearr}(d). Prepend $4t(d+1)$ copies of
$x_1$, and let the tortoise perform the at most $4(d+1)$ rotations of Lemma~\ref{lem:rebuild}, each at
depth at most $2$, one every $t$ copies. Since $P$ stays top-closed, each copy costs $O(d)$. This
reaches $F_1$, respects the definition of a $t$-tortoise, and adds $O(tn^2)$ to the tortoise's cost. So
Theorems~\ref{thm:any} and~\ref{thm:root} then hold with an extra additive $O(ctn^2)$.

\paragraph{Greedy.}
Theorem~\ref{thm:any} applies to any BST implementation of Greedy~\cite{Lucas88,DBLP:conf/esa/Munro00,DBLP:conf/soda/DemaineHIKP09}. To conclude
something about Greedy itself, as Theorem~\ref{thm:root} does for move-to-root algorithms such as splay trees, one would need its cost
not to drop when accesses are repeated. This is not obvious. In the geometric view, a repeat of $x_i$
breaks the tie between $x_i$ and the other keys touched at time $i$, and this changes later rows: Greedy
touches $5$ points on $2,1,3$ and $7$ on $2,1,1,3$. A version of Theorem~\ref{thm:root} holds for
Greedy as soon as $\mathrm{Greedy}_T(X)=O\big(\mathrm{Greedy}_T(X^{(K)})+\sum_ik_i\big)$ for all $T$, $X$
and $k$. Since $X$ is a subsequence of $X^{(K)}$, this is a special case, with an additive term, of the
approximate monotonicity of Levy and Tarjan~\cite{DBLP:conf/soda/LevyT19,DBLP:journals/corr/abs-1907-06310}.
Greedy is not exactly monotone: removing accesses can increase its cost by a factor of
two~\cite{DBLP:conf/stacs/SadehK23} and by a factor arbitrarily close to $9/4$~\cite{L26b}. This does not rule
out the condition above, which allows a constant factor.

\section*{Acknowledgments}
I thank Benjamin Aram Berendsohn very much for the discussions without which this paper would not have
happened, and for his hospitality during my visit to the Max Planck Institute for Informatics in
Saarbr\"ucken.

\section*{Funding}
John Iacono is supported by the Fonds de la Recherche Scientifique -- FNRS.

\section*{AI statement}
AI tools were used extensively in this work. The main ideas were generated by the author; AI was
used to flesh out the details, in particular to get the simulations and transformations correct in all their details. The writing is a mix of
text written by the author and edited with AI, and text drafted with AI and edited by the author.
The author takes full responsibility for the contents of this paper.

\bibliographystyle{alpha}
\bibliography{refs}
\end{document}